\documentclass[pdflatex,sn-mathphys-num]{sn-jnl}
\usepackage[T1]{fontenc}
\usepackage[utf8]{inputenc}
\usepackage{lmodern,microtype}
\usepackage{amsmath,amssymb,bm}
\usepackage{booktabs}
\usepackage{xcolor,graphicx}
\hypersetup{hidelinks,bookmarksdepth=2,pdftitle={Accelerating thin shells with geodesic passengers},pdfauthor={Nelson Bolívar, Gabriel Abellán and Ivaylo Vasilev}}
\begin{document}

\title[Accelerating thin shells with geodesic passengers]{Accelerating thin shells with geodesic passengers}

\author*[1,2]{\fnm{Nelson} \sur{Bol\'{\i}var}}\email{nelson.e.bolivar@ucv.ve}
\author[1,2]{\fnm{Gabriel} \sur{Abell\'an}}
\author[2]{\fnm{Ivaylo} \sur{Vasilev}}
\affil[1]{\orgdiv{Departamento de F\'{\i}sica, Facultad de Ciencias}, \orgname{Universidad Central de Venezuela}, \orgaddress{\street{Av.\ Los Ilustres}, \city{Caracas}, \postcode{1041-A}, \country{Venezuela}}}
\affil[2]{\orgname{Astrum Drive Technologies}, \orgaddress{\street{Dallas Pkwy Unit 120 B}, \city{Frisco}, \state{TX}, \postcode{75034}, \country{USA}}}

\abstract{Can an accelerating shell carry a freely falling passenger from one resting place to another while its cavity remains flat? We join a Minkowski interior to a Kinnersley photon rocket across a timelike shell. The shell recoils against outgoing null radiation. A boundary condition at the equator keeps the same complete timelike geodesic inside the cavity throughout acceleration, cruise and braking. For sufficiently small pulse amplitudes, analytic estimates give a smooth wall and uniform bounds on its surface stress. Both the wall and the radiation satisfy the dominant and strong energy conditions, including the surface contribution for observers crossing the wall. A bound on the Taylor remainder proves that the exact wall has a nonspherical section. Between pulses, spherical contractions restore the compactness needed to repeat the construction. The amplitudes covered by the proof are extremely small, but a finite sequence reaches any prescribed finite rapidity {\unboldmath$\Xi$}. A reflected sequence restores the initial exterior velocity. The final mass and cavity radius are each {\unboldmath$e^{-6\Xi}$} times their initial values. Two distant observers can determine the positive displacement of the geodesic passenger by comparing elapsed proper times without synchronizing their clocks.}


\maketitle

\section{Introduction}
A flat cavity admits inertial observers. Whether an accelerating wall can keep one such observer inside throughout a journey depends on the motion of the boundary. We show that an isolated thin shell can recoil against its own radiation, return to rest in its initial exterior frame and carry the same freely falling passenger to a different position. We require the dominant energy condition (DEC) and the four-dimensional strong energy condition (SEC) throughout the motion.

We use the Israel junction conditions \cite{Israel1966} to match a Minkowski interior to the Kinnersley photon rocket \cite{Kinnersley1969,Bonnor1994,Podolsky2011}. The rocket loses momentum through outgoing null matter and emits no gravitational waves \cite{Damour1995}. The key is to choose the slope of the wall at the equator so that the center follows a timelike geodesic in the interior. We prove existence for a single small pulse, bound the surface stresses for the full range of wall data attained by that pulse and join successively rescaled pulses. Two exterior clocks then distinguish a net displacement from a mere change of velocity.

The relation between an accelerated shell and an inertial frame in its interior has a long history. Charged shells and weak fields provide examples of linear dragging \cite{Pfister2005,LBK1999,LBK2012}. Arnfinnsson and Gr{\o}n matched a flat interior to a C-metric exterior \cite{ArnfinnssonGron2014}. Free particles inside their uniformly accelerated shell share its acceleration relative to the asymptotic region, and the DEC fails near the collapse limit. Here radiation supplies the impulse and the shell satisfies both energy conditions through a complete trip. The SEC includes the contribution seen by timelike observers crossing the wall.

The same question arises in the study of subluminal warp shells \cite{BobrickMartire2021,Fuchs2024}. Energy restrictions on specific shift geometries depend on the metric, its regularity and the definition of motion \cite{Alcubierre1994,Natario2002,PfenningFord1997,LoboVisser2004,SSV2022,Barzegar2026,BuchertFrackowiak2026}. Fuchs and collaborators exhibit geodesic transport at constant velocity and compare light travel times \cite{Fuchs2024}. In the present problem a passenger held at a fixed point of a rigid cabin can require support even in flat spacetime. For example, the stationary photon-rocket cabin in Appendix~\ref{app:supported} gives $a_{\rm in}=a/N^2$ at first order, with $N^2=1-2M/R$.

Le's exact junctions already give global flat cavities, strict surface DEC, successive burns with static ends and the mass law $m_f/m_i=e^{-3L}$ for accumulated exterior rapidity $L$ \cite{Le2026}. We retain the meridional flatness method. In Le's static-to-static family the datum $R_q(u,0)=0$ gives an accelerated center in the interior Minkowski frame. Our condition \eqref{eq:beta} cancels the transverse connection of the quotient metric there. It allows one inertial worldline to remain in the cavity through both the pulses and the intervening contractions.

The solution specifies the boundary response and assumes a shell already present at both static ends. We treat the passenger as a test observer. A material law that produces this response and a proof of stability would be needed to describe a self-consistent material vehicle.

Section~\ref{sec:exact} constructs one exact pulse and its source. Section~\ref{sec:finite} extends it to prescribed finite rapidity. Section~\ref{sec:mission} proves operational displacement after braking. Appendix~\ref{app:existence} gives the analytic existence estimates, and Appendix~\ref{app:dec} describes the uniform bounds on the surface stress. We use $G=c=1$, signature $(-+++)$, and $G_{\mu\nu}=8\pi T_{\mu\nu}$.

\begin{figure}[htbp]
\centering\includegraphics[width=\linewidth]{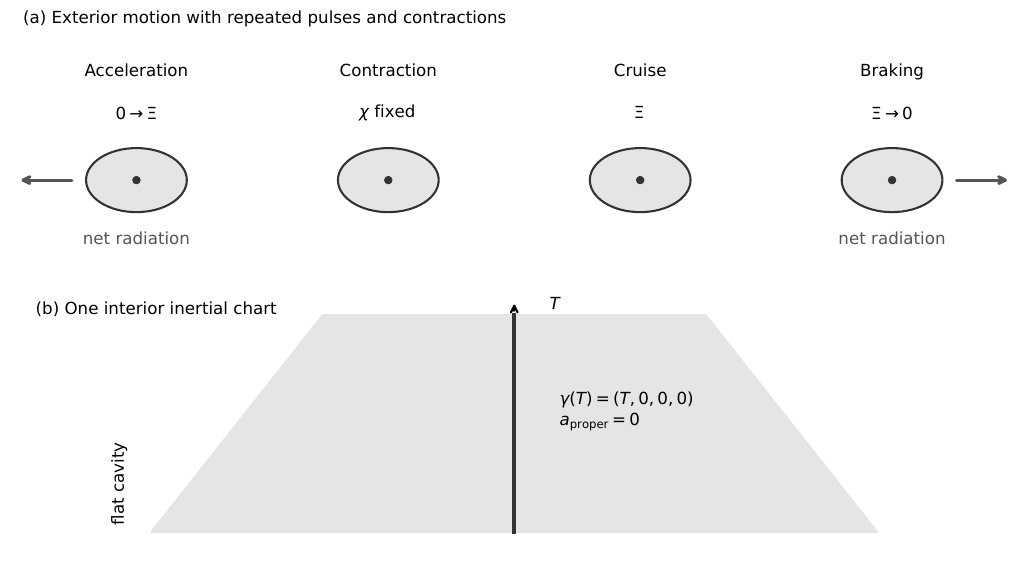}
\caption{Motion from rest to rest. The upper panel groups successive pulses and spherical contractions. The arrows show the net momentum radiated in each phase, opposite to the acceleration. The shell cruises at constant rapidity. The lower panel uses the interior inertial chart, where the same passenger remains on $\gamma(T)=(T,0,0,0)$ with zero proper acceleration. Wall widths and phase lengths are schematic and do not specify an exterior trajectory of the passenger.}
\label{fig:mission}
\end{figure}
\section{An exact pulse with a geodesic center}
\label{sec:exact}
\subsection{Exterior and boundary data}
Let $q=\cos\vartheta$, $w=1-q^2$, and let a prime denote $u$ differentiation. The exact exterior is
\begin{align}
ds_+^2={}&\left(-1+\frac{2m}{r}-2arq+a^2r^2w\right)du^2
 -2du\,dr\nonumber\\
&+2ar^2du\,dq+r^2\left(\frac{dq^2}{w}+w\,d\varphi^2\right).
\label{eq:exactmetric}
\end{align}
Its only nonzero covariant matter component is
\begin{equation}
T^+_{uu}=\frac{-m'-3maq}{4\pi r^2}.
\label{eq:source}
\end{equation}
The outgoing field $k=\partial_r$ is future null and affine geodesic. We set $m'=-3m|a|$; the radiation then obeys DEC and SEC for either sign of $a$. Indeed $g^{uu}=0$ makes the null dust traceless, and its density is $3m|a|(1-\operatorname{sgn}(a)q)/(4\pi r^2)\geq0$.

Let $\mathcal L=r^2T^+_{uu}$. In the instantaneous rest frame of the exterior four-momentum $P^\mu=m e_0^\mu$, the angular measure is $d\Omega=2\pi\,dq$. Its energy and axial-momentum fluxes are
\begin{align}
\mathcal P_{\rm rad}&=\int\mathcal L\,d\Omega=-m',\nonumber\\
P'_{\rm rad,z}&=\int q\mathcal L\,d\Omega=-ma.
\label{eq:radiativemoments}
\end{align}
For nonzero emission at saturation, the momentum-to-energy efficiency is $\eta=|P'_{\rm rad,z}|/\mathcal P_{\rm rad}=1/3$ \cite{Le2026}. With units restored, this corresponds to an effective exhaust speed $c/3$; the photons propagate at $c$. This balance concerns the exterior total momentum. The passenger's interior geodesic is determined by the boundary datum below.

For a positive pulse normalize the initial radius to one and choose
\begin{align}
L_0&=1000,\qquad m(0)=\frac38,\nonumber\\
f(t)&=\begin{cases}\exp[4-t^{-1}-(1-t)^{-1}],&0<t<1,\\0,&\text{otherwise},\end{cases}\nonumber\\
a(u)&=\alpha f(u/L_0),\qquad
m(u)=\frac38\exp\left(-3\int_0^u a(v)\,dv\right),\nonumber\\
0&<\alpha\leq\alpha_*:=\frac{1}{2^{32}10^{123}}.
\label{eq:pulse}
\end{align}
The rational amplitude bound is sufficient for the analytic estimates below. It is not an estimate of the largest admissible acceleration. Both endpoints are flat to every order in the nonconstant data.

Write the exterior wall as $r=R(u,q)$. Its first fundamental form satisfies
\begin{align}
h_{uu}&=-1+2m/R-2aRq+a^2R^2w-2R_u,\nonumber\\
h_{uq}&=aR^2-R_q,\quad h_{qq}=R^2/w,\quad h_{\varphi\varphi}=R^2w.
\end{align}
Removing the circumferential radius $\rho=R\sqrt w$ leaves a two-dimensional metric
\begin{equation}
b=h-d\rho^2-\rho^2d\varphi^2
 =E\,du^2+2F\,du\,dq+G\,dq^2,
\end{equation}
where
\begin{align}
E&=-1+2m/R-2aRq+a^2R^2w-2R_u-wR_u^2,\nonumber\\
F&=aR^2-R_q-R_u(wR_q-Rq),\nonumber\\
G&=R^2+2RqR_q-wR_q^2,\quad \Delta=EG-F^2.
\label{eq:quotient}
\end{align}
Here $Rq$ means $R$ times $q$; $R_q$ denotes a derivative. Flatness of $b$ permits a Minkowski embedding of the full wall.

We impose $R(u,0)=1$ and choose
\begin{align}
R_q(u,0)&=\beta(u),\nonumber\\
\beta&=\frac{(1-2m)a'-E_0a+am'}{E_0(m-a^2)+m'+aa'},\nonumber\\
E_0&=-1+2m+a^2.
\label{eq:beta}
\end{align}
The equatorial center is the interior observer selected by this datum. Geodesic containment does not require coincidence with the pole midpoint or volume centroid during a pulse. At $q=0$, write $v=R_q$ and $B=R_{uq}$. Direct differentiation of Eq.~\eqref{eq:quotient} gives
\begin{align}
2\Delta\,\Gamma^q_{uu}&=\mathcal N,\nonumber\\
\frac{\mathcal N}{2}&=v\{E_0(m-a^2)+m'+aa'\}\nonumber\\
&\quad+(-1+2m)a'+E_0a-am'.
\end{align}
The mixed derivative $B$ cancels. Equation~\eqref{eq:beta} therefore makes the equatorial curve geodesic in $b$. Its retarded-time parameter $u$ is generally nonaffine: on this curve $\Gamma^u_{uu}=E_0'/(2E_0)$, whereas proper time $T$ is affine. Setting $R_q=0$ would generally describe a supported center instead.

\subsection{Existence and global cavity}
The exact flatness equation can be solved for $R_{qq}$ without truncating in $\alpha$. With $\operatorname{adj}b=\bigl(\begin{smallmatrix}G&-F\\-F&E\end{smallmatrix}\bigr)$, define
\begin{align}
v_b&=(E_q,G_u),\quad t_b=(E_u,2F_u-E_q),\nonumber\\
s_b&=(2F_q-G_u,G_q),\nonumber\\
P&=\Delta(4F_{uq}-2E_{qq}-2G_{uu})\nonumber\\
&\quad+v_b\operatorname{adj}(b)v_b^{\mathsf T}
 -t_b\operatorname{adj}(b)s_b^{\mathsf T}.
\label{eq:flatness}
\end{align}
This is $4\Delta^2$ times the Gaussian curvature. Third derivatives of $R$ cancel, and $P$ is affine in $R_{qq}$. Writing
\begin{equation}
J=(R-1,R_u,R_q,R_{uu},R_{uq}),\quad
H=-\frac{P|_{R_{qq}=0}}{P_{R_{qq}}},
\label{eq:H}
\end{equation}
the equation is $R_{qq}=H(q,J;m,a,m',a')$.

The analytic estimates in Appendix~\ref{app:existence} construct a unique real solution on $0<u<L_0$, $|q|<17/16$, with the data \eqref{eq:beta}. It extends smoothly by $R=1$ outside the pulse. The same estimates give $R>0$, $E<0$, $\Delta<0$ and uniform small bounds on the derivatives of the wall entering the junction conditions. The analyticity domain extends across $q=\pm1$; these coordinate poles are not wall boundaries.

Since the strip is simply connected and $b$ is flat, its parallel orthonormal coframe integrates globally to $b=-dT^2+dz^2$. Normalize the equatorial geodesic by $z(u,0)=0$, with $T$ its proper clock, and choose $T_u>0$ and Jacobian $\sqrt{-\Delta}$. The interior wall is
\begin{equation}
X(u,\mathbf n)=
\bigl(T,Rn_1,Rn_2,z\bigr),\qquad q=n_3,
\label{eq:embedding}
\end{equation}
for $\mathbf n\in S^2$. In each static end $T=s_eu+c_e$, $z=q$, with $s_e=\sqrt{1-2m_e}>0$.

There is a global embedding, not merely a local immersion. At fixed $T$, the unique solution $u=U(T,q)$ satisfies
\begin{equation}
\frac{d}{dq}z(U(T,q),q)=\frac{\sqrt{-\Delta}}{T_u}>0.
\end{equation}
Thus $T,z$ determine $u,q$ uniquely. The angular components recover $n_1,n_2$, and the static ends imply properness. Each section bounds a ball containing $(T,0,0,0)$, since its equatorial radius is one and its height is monotone. These balls form one flat cavity containing the complete inertial line
\begin{equation}
\gamma(T)=(T,0,0,0),\qquad \nabla_{\dot\gamma}\dot\gamma=0.
\end{equation}

\subsection{Global exterior, source and energy condition}
Use a single auxiliary Minkowski frame with
\begin{align}
e_0&=(\cosh\chi,0,0,\sinh\chi),\nonumber\\
e_3&=(\sinh\chi,0,0,\cosh\chi),\qquad \chi'=a,\nonumber\\
Z'&=e_0,\qquad \Phi=Z+r(e_0+n_ie_i).
\label{eq:Phi}
\end{align}
The transverse basis vectors are fixed. Then $g_+=\Phi^*\eta+(2m/r)du^2$. Bounded $\chi$ gives a unique retarded inverse: for a point $x$ away from $Z$, the function $x^0-Z^0(u)-|\mathbf x-\mathbf Z(u)|$ is strictly decreasing, with derivative at most $-\exp(-\sup|\chi|)$, and has both opposite infinite limits. The resulting $r>0$ and angular coordinates recover $\Phi^{-1}$.

The proper timelike boundaries of the cavity and exterior have the same first form. Their identification yields a Hausdorff spacetime with local Gaussian normal charts. Its metric is continuous and locally Lipschitz, smooth on each side, as required for a distributional shell curvature \cite{GerochTraschen1987,MarsSenovilla1993}. With a normal pointing from cavity to exterior on both sides, $[K]=K^+-K^-$, Israel's source \cite{Israel1966,Poisson2004} is
\begin{equation}
8\pi S_{ab}=-[K_{ab}]+h_{ab}[K].
\label{eq:Israel}
\end{equation}
Only this normal jump produces a singular Einstein tensor. Smooth static cuts and smooth sphere charts introduce no temporal or polar delta sources.

The source of this same embedding satisfies strict surface DEC throughout the range of radii and derivatives in Appendix~\ref{app:dec}. The exterior null dust obeys DEC by Eq.~\eqref{eq:source}, and the interior is vacuum. Consequently the full distributional source obeys DEC, with strict inequalities on the surface. Codazzi and Gauss give the surface flux and normal-force balances
\begin{equation}
D_bS^b{}_a=-[T_{na}],\qquad S_{ab}\overline K^{ab}=[T_{nn}],
\end{equation}
without imposing an equation of state.

\subsection{Four-dimensional energy conditions}
In the wall's Type-I rest frame, the ambient surface coefficient is $\operatorname{diag}(\epsilon,P_1,P_2,0)$. The last entry is the normal pressure, which must be retained for observers crossing the wall. Define
\begin{align}
\mu_{\rm N}&=\min(\epsilon,\epsilon+P_1,\epsilon+P_2),\nonumber\\
\mu_{\rm W}&=\min(\epsilon,\mu_{\rm N})=\mu_{\rm N},\nonumber\\
\mu_{\rm D}&=\min(\epsilon,\epsilon-|P_1|,\epsilon-|P_2|),\nonumber\\
\mu_{\rm S}&=\min(\mu_{\rm N},\epsilon+P_1+P_2).
\label{eq:fourmargins}
\end{align}
Nonnegative margins establish NEC, WEC, DEC and SEC, respectively. These are the Type-I criteria in four spacetime dimensions \cite{MaedaMartinez2020}, with zero normal pressure for the surface coefficient. NEC and WEC coincide for this zero-normal-pressure coefficient; this is not a general equivalence. SEC uses the four-dimensional trace reversal $S_{\mu\nu}-g_{\mu\nu}S/2$.

Use ambient orthonormal indices $A,B=0,1,2,3$, with direction $3$ normal to the wall. For a timelike vector $V$, put $N=-V\cdot V>0$. The trace-reversed contraction is
\begin{align}
\mathcal S(V)&:=\left(S_{AB}-\tfrac12\eta_{AB}S\right)V^AV^B,\nonumber\\
\mathcal S(V)&=(V^3)^2\epsilon+(V^1)^2(\epsilon+P_1)\nonumber\\
&\quad+(V^2)^2(\epsilon+P_2)
+\tfrac N2(\epsilon+P_1+P_2).
\label{eq:SECcone}
\end{align}
The normal direction supplies the $\epsilon$ inequality. Appendix~\ref{app:dec} reconstructs the same Israel coefficient and bounds all four terms over the full domain of wall data, including the regular limits at both poles. An independent rational interval evaluation gives the conservative uniform bound $8\pi R_0\mu_{\rm S}\geq0.829241$, with $R_0=1$ for the normalized pulse. Here $R_0$ is the initial scale, not the varying instantaneous radius.

\begin{figure}[htbp]
\centering\includegraphics[width=\linewidth]{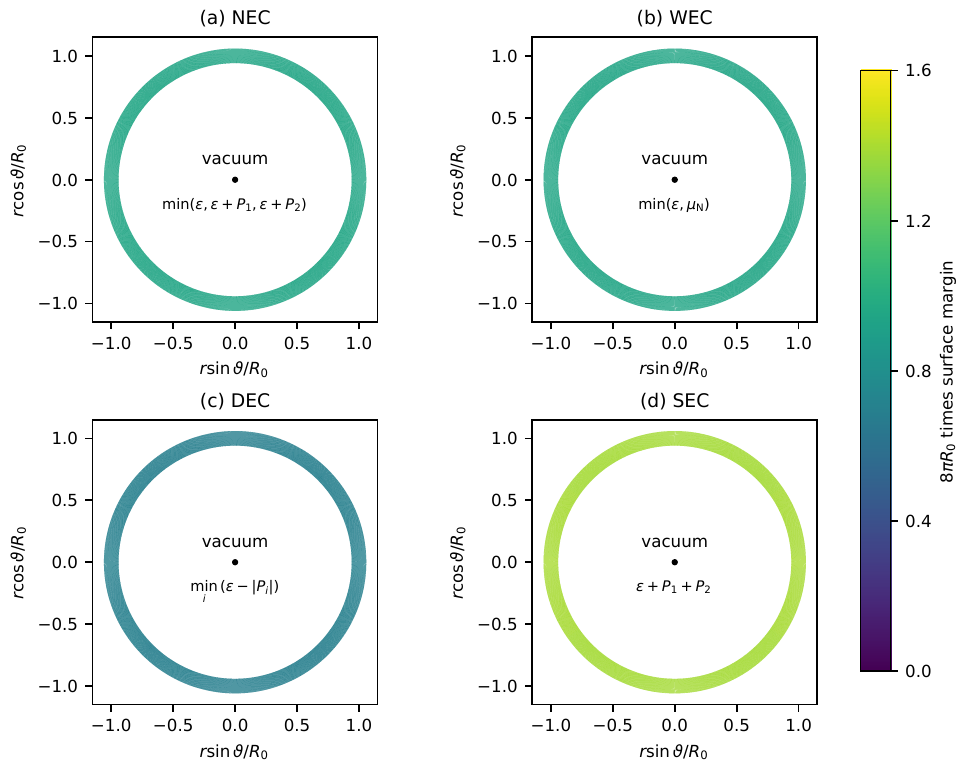}
\caption{Surface energy conditions on the reference sphere $R=R_0$, in exterior radial coordinates. Colors are lower bounds on $8\pi R_0$ times the displayed margin, minimized over the mass cells and remaining parameter ranges of Appendix~\ref{app:dec}. The circle marks the reference radius of the vacuum cavity. NEC and WEC coincide here because the normal pressure vanishes. The SEC panel displays $\epsilon+P_1+P_2$; complete SEC also requires the NEC inequalities. A finer interval calculation gives global lower bounds $0.9418086260$ for NEC and WEC, $0.6836951924$ for DEC, and $1.3825695998$ for the SEC trace term, all rounded down. Thus the complete SEC margin of that enclosure is at least $0.9418086260$.}
\label{fig:fourconditions}
\end{figure}

Figure~\ref{fig:fourconditions} compares the surface margins on the reference sphere. The SEC panel isolates the extra trace inequality; its positivity is combined with the NEC inequalities in Eq.~\eqref{eq:fourmargins}. The plotted lower bounds and the uniform bound use different subdivisions of the parameter range and can therefore differ.

\begin{figure}[htbp]
\centering\includegraphics[width=\linewidth]{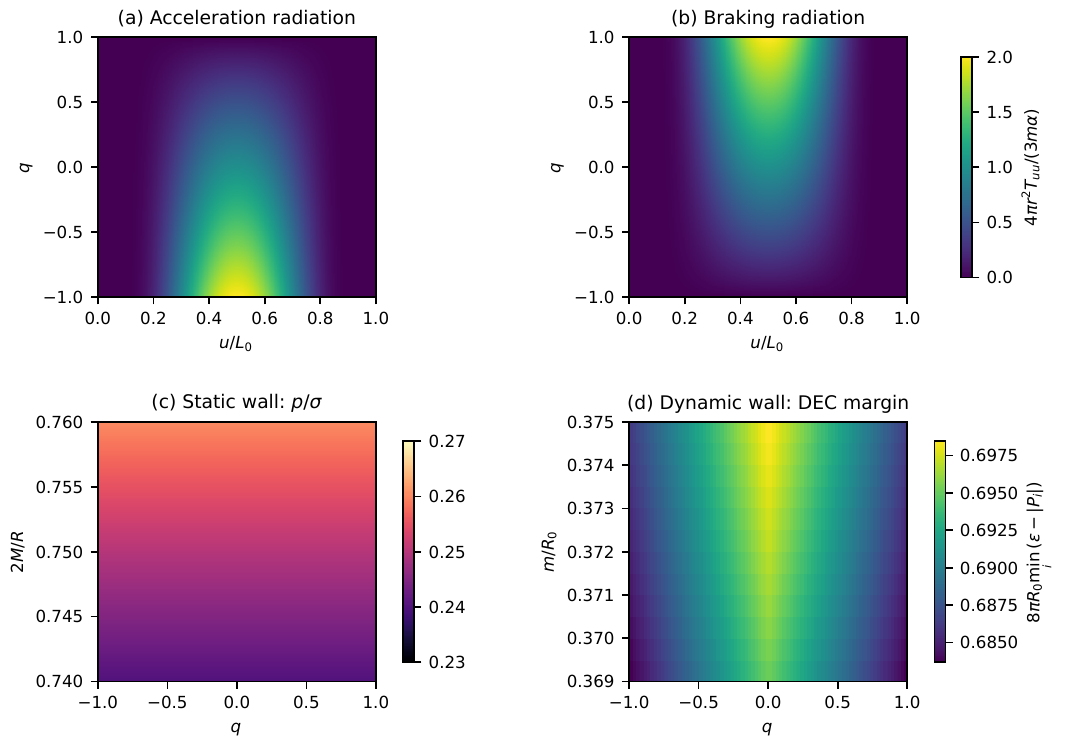}
\caption{Radiation and wall stresses. (a,b) The outgoing profiles $f(u/L_0)(1\mp q)$ for acceleration and braking. (c) The static pressure ratio $p/\sigma=(1-\sqrt{1-2M/R})/(4\sqrt{1-2M/R})$ stays below unity. (d) Lower bounds on $8\pi R_0\min_i(\epsilon-|P_i|)$ in the rest frame of the wall. Each of the 80 angular and 12 mass subdivisions retains the other parameter ranges of Appendix~\ref{app:dec}. The smallest lower bound, rounded down, is $0.6836951924$. Reflection gives the braking case.}
\label{fig:energy}
\end{figure}

Figure~\ref{fig:energy} compares the angular distribution of the radiation with the stress on the wall. Reversing the thrust exchanges the radiation-free poles. The lower bound in panel (d) stays positive across all cells, including those that touch the poles.

\begin{figure}[htbp]
\centering\includegraphics[width=\linewidth]{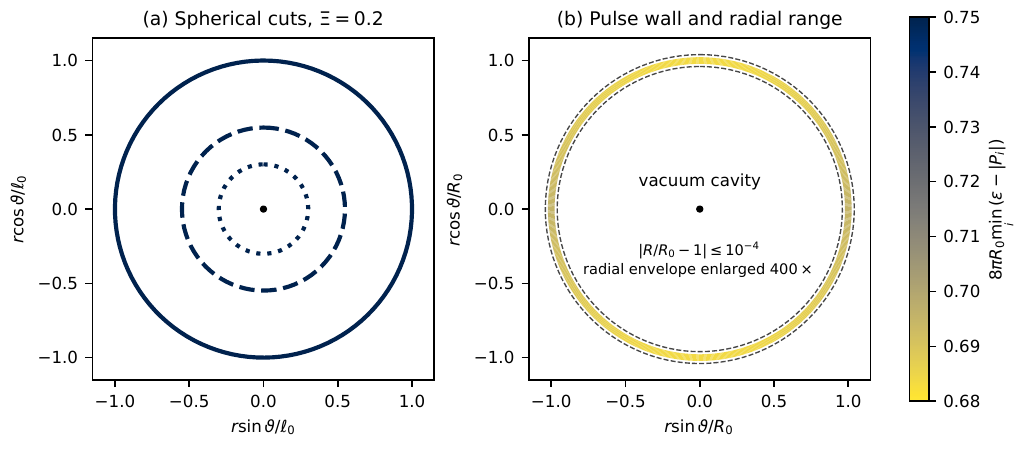}
\caption{Shell geometry and surface DEC in exterior radial coordinates. (a) Spherical sections before acceleration and after the contractions for the illustrative maximum rapidity $\Xi=0.2$, with radii $\ell_0$ (solid), $\ell_0e^{-3\Xi}$ (dashed) and $\ell_0e^{-6\Xi}$ (dotted). Each has compactness $2M/\ell=3/4$ and exact dimensionless surface DEC margin $8\pi\ell(\epsilon-|p|)=3/4$. The common origin permits a comparison of sizes. (b) The circle locates the reference wall $R=R_0$. Its colors are angular lower bounds on $8\pi R_0\min_i(\epsilon-|P_i|)$, minimized over the mass cells of Fig.~\ref{fig:energy}. Dashed circles display the allowed radial range $|R/R_0-1|\leq10^{-4}$ with departures enlarged $400$ times.}
\label{fig:bubble}
\end{figure}

Figure~\ref{fig:bubble} places the surface DEC margin on a meridional coordinate view of the shell. Spherical cuts show the exact cumulative change of scale. During a pulse, the wall lies within the displayed radial range; the estimate does not determine a pointwise deformation profile. The colors give angular lower bounds on the proper-frame surface DEC margin, not a volume density in the vacuum cavity.

\subsection{Temporal geometry of the pulse wall}
\label{sec:shape}
A radial dipole in the exterior coordinates does not by itself establish a change of shape. To distinguish shape from translation, take sections at equal interior time $T$. Let $z_\pm(T)$ be the two pole positions, and define their midpoint and half separation by
\begin{equation}
c_p=\tfrac12(z_++z_-),\qquad a_p=\tfrac12(z_+-z_-).
\end{equation}
The squared-radius residual relative to the sphere through those poles is
\begin{equation}
\mathcal Q(T,q;\alpha)=\rho^2+(z-c_p)^2-a_p^2.
\label{eq:shapeResidual}
\end{equation}
Here $\rho$ and $z$ are evaluated at $u=U(T,q;\alpha)$, rather than at a common exterior retarded time.

Consider formal coefficients in $\alpha$, with no factorial in the second-order term. Write $f_0(u)=f(u/L_0)$ and $b_1=-8(f_0+f_0')/3$. At first order $R=1+\alpha b_1q$ and $z=q+\alpha b_1q^2$. The equal-$T$ section is a translated unit sphere with center $\alpha b_1(2T)$, so the first-order coefficient of $\mathcal Q$ vanishes. At second order Appendix~\ref{app:shape} gives
\begin{align}
[\alpha^2]\mathcal Q&=C(2T)(q^2-1),\nonumber\\
C(u)&=\frac49\bigl[147f_0^2+96f_0f_0'-144f_0f_0''\nonumber\\
&\quad+248(f_0')^2+256f_0'f_0''+128(f_0'')^2\bigr].
\label{eq:shapeCoefficient}
\end{align}
All derivatives are with respect to $u$. The notation $[\alpha^2]$ denotes the coefficient of the second power of the amplitude. The corresponding radial coefficient relative to the pole sphere is $\delta r_2=-C(2T)\sin^2\vartheta/2$.

At the pulse midpoint, $f_0=1$, $f_0'=0$ and $f_0''=-32/L_0^2$. For $L_0=1000$, Eq.~\eqref{eq:shapeCoefficient} gives exactly $C(500)=143559187628/2197265625$, or approximately $65.3353813916$. Thus the first nonspherical term of the formal section is of second order and has a smaller equatorial radius than the pole sphere at that time. Appendix~\ref{app:remainder} transfers this coefficient to the exact analytic branch and controls the complete remainder. With the interior clock shifted to $\widehat T(500,0;\alpha)=0$, it proves
\begin{equation}
\widehat{\mathcal Q}(0,0;\alpha)<-65\alpha^2,
\qquad 0<\alpha\leq\alpha_{\rm rem}.
\end{equation}
Here $\alpha_{\rm rem}>0$ is the upper bound on the pulse amplitude derived in Appendix~\ref{app:remainder}. Thus the exact central section is nonspherical at nonzero amplitude. The relative remainder is below $0.16\%$ of the second-order term on this interval. The bound is too small to give a practical amplitude and does not constrain the remainder at the ends of the pulse.

\begin{figure}[htbp]
\centering\includegraphics[width=\linewidth]{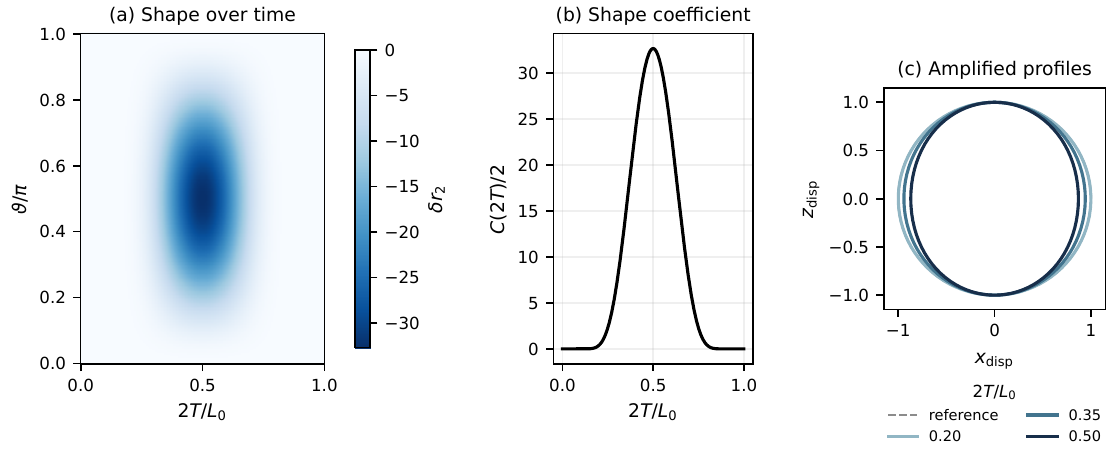}
\caption{Formal second-order shape evolution in the interior inertial frame. (a) The radial coefficient $\delta r_2=-C(2T)\sin^2\vartheta/2$ relative to the sphere defined by the pole midpoint and half separation. (b) Its amplitude coefficient $C(2T)/2$, calculated from Eq.~\eqref{eq:shapeCoefficient}. The phase $2T/L_0$ uses the background clock $T=u/2$, with $L_0=1000$. (c) Meridional display profiles at phases $0.20$, $0.35$ and $0.50$, drawn with $r_{\rm disp}=1+0.004\,\delta r_2$, $x_{\rm disp}=r_{\rm disp}\sin\vartheta$ and $z_{\rm disp}=r_{\rm disp}\cos\vartheta$. The dashed unit circle is the reference pole sphere. The factor $0.004$ magnifies the shape coefficient for display. Appendix~\ref{app:remainder} treats the exact wall at much smaller amplitudes.}
\label{fig:temporalshape}
\end{figure}

Figure~\ref{fig:temporalshape} shows the time and angular dependence of this coefficient. Its map separates the vanishing polar departure from the equatorial departure during the pulse. The amplified profiles show the angular pattern after removing translation and the change of pole radius. They complement the radii after the spherical contractions and the radial range of Fig.~\ref{fig:bubble}; they do not replace the analytic wall construction.

\section{Prescribed finite endpoint rapidity}
\label{sec:finite}
\subsection{Observable and scaling}
In a static end the Killing generator $\partial_u$ agrees with $s_e\partial_T$ in the cavity and $e_0(\chi_e)$ at infinity. Two opposite photons of equal proper emission frequency $\nu_0$ from the center therefore give
\begin{equation}
\nu_\pm=s_e\nu_0e^{\pm\chi_e},\quad
Q_e=\frac{\nu_+}{\nu_-}=e^{2\chi_e}.
\label{eq:frequency}
\end{equation}
The junction preserves tangential Killing energy, and $\partial_r$ carries it to infinity. The clock factor cancels in $Q_e$. Thus $\tfrac12\log(Q_f/Q_i)$ identifies an endpoint boost in one exterior frame. It is not a velocity change in the flat interior or an assertion about the center's spatial trajectory during a burn.

Let $B_0=\int_0^1 f(t)dt$ and $\kappa_0=L_0\alpha_*B_0>0$. For a prescribed finite $\Xi>0$, set
\begin{align}
N&=\lceil\Xi/\kappa_0\rceil,\nonumber\\
\kappa_j&=\kappa_0\quad(j<N),\qquad
\kappa_N=\Xi-(N-1)\kappa_0,\nonumber\\
\alpha_j&=\kappa_j/(L_0B_0).
\end{align}
Every pulse is admissible and $\sum_j\kappa_j=\Xi$. At scale $\ell_j>0$, set $u-u_j=\ell_js$, $r=\ell_j\hat r$, $m=\ell_j\hat m$, $a=\hat a/\ell_j$. The metric scales by $\ell_j^2$, and orthonormal surface stresses by $\ell_j^{-1}$, so DEC, SEC and geodesicity persist. The pulse ends at radius $\ell_j$ but mass $3\ell_je^{-3\kappa_j}/8$. A fixed-radius repetition would eventually leave the proved compactness range.

\subsection{Spherical contraction between pulses}
Put $k_j=e^{-3\kappa_j}$, $M_j=3\ell_jk_j/8$, and
\begin{align}
\mathcal H(t)&=B_0^{-1}\int_0^t f(x)dx,\nonumber\\
R_c(\tau)&=\ell_j\left[1-(1-k_j)
\mathcal H\left(\frac{\tau}{1000\ell_j}\right)\right],
\label{eq:reset}
\end{align}
where $0\leq\tau\leq1000\ell_j$ is wall proper time and $\mathcal H$ is extended by constants. Take a Schwarzschild exterior of constant mass $M_j$ and a spherical flat interior. With $v=\dot R_c$, $a_c=\ddot R_c$, and $F_+=\sqrt{1-2M_j/R_c+v^2}$, $F_-=\sqrt{1+v^2}$, the exact stresses are
\begin{align}
\sigma&=\frac{F_--F_+}{4\pi R_c},\nonumber\\
8\pi p&=\frac{a_c+M_j/R_c^2}{F_+}-\frac{a_c}{F_-}
 +\frac{F_+-F_-}{R_c}.
\label{eq:resetstress}
\end{align}
They obey $\dot\sigma+2v(\sigma+p)/R_c=0$. The bounds $B_0\geq e^{-1/2}/3$, $f\leq1$, $|\mathcal H'|<5$, $|\mathcal H''|<54$, and $1-k_j\leq3\kappa_j$ put the entire contraction inside
\begin{equation}
\frac{2M_j}{R_c}\in[.74,.76],\quad
v\in[-10^{-4},0],\quad |R_ca_c|\leq10^{-4}.
\end{equation}
Interval evaluation of Eq.~\eqref{eq:resetstress} on this full box gives
\begin{equation}
8\pi R_c\sigma>\tfrac12,\qquad
8\pi R_c(\sigma\pm p)>\tfrac12.
\label{eq:resetdec}
\end{equation}
The shell thus satisfies strict DEC throughout the contraction.

The strong condition imposes a distinct limit on radial acceleration. Set $x=2M_j/R_c$ and $y=R_c\ddot R_c$. Equation~\eqref{eq:resetstress} gives the exact factorization
\begin{align}
8\pi R_c(\sigma+2p)
&=\frac{2(F_--F_+)}{F_-F_+}
\left[y+\frac{F_-(F_-+F_+)}2\right].
\label{eq:SECreset}
\end{align}
For $M_j>0$ and $F_+>0$, $\sigma>0$. Ambient SEC holds if and only if
\begin{equation}
y\geq-\frac12F_-(F_-+F_+).
\label{eq:SECthreshold}
\end{equation}
This bound also implies $\sigma+p\geq0$, whose threshold is the weaker $y\geq-F_-(F_-+3F_+)/2$. At $v=0$ and $x=3/4$, SEC requires $y\geq-3/4$. The contraction stays well within the allowed region. Rational interval bounds over the full parameter range for the contraction give $8\pi R_c\sigma\geq0.9800$, $8\pi R_c(\sigma+p)\geq1.2152$ and $8\pi R_c(\sigma+2p)\geq1.4504$, rounded down.

\begin{figure}[htbp]
\centering\includegraphics[width=0.62\linewidth]{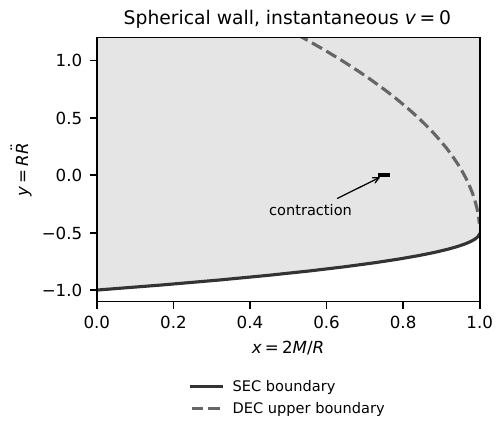}
\caption{Exact spherical-wall limits at instantaneous $v=0$. SEC holds on and above $y=-(1+\sqrt{1-x})/2$ (gray region), where $x=2M/R_c$ and $y=R_c\ddot R_c$. The dashed curve $y=(5\sqrt{1-x}-1)/2$ is the separate upper DEC boundary, not its complete allowed region. At $x=3/4$ these boundaries are $-3/4$ and $3/4$. During contraction, $x\in[.74,.76]$ and $|y|\leq10^{-4}$. The vertical extent of this region is smaller than the line width at this scale.}
\label{fig:seclimits}
\end{figure}

Figure~\ref{fig:seclimits} shows the exact spherical threshold at zero instantaneous radial velocity. Static positive-mass shells satisfy NEC, WEC and SEC throughout $0<x<1$, while DEC imposes $x\leq24/25$. The chosen $x=3/4$ meets both. The spherical threshold does not determine a maximal amplitude for the nonspherical pulses.

The interior contraction is $(T(\tau),R_c\mathbf n)$, with $\dot T=F_->0$. Its center is the same inertial line. The exterior clock obeys
\begin{equation}
\frac{du}{d\tau}=\frac{F_+-v}{1-2M_j/R_c}>0.
\end{equation}
The endpoint radius is $\ell_{j+1}=\ell_jk_j$, recovering $M_j=3\ell_{j+1}/8$. All nonconstant derivatives vanish at the joining cuts. Time translations, with fixed interior axes and no boosts, join the center and wall embeddings smoothly.

The concatenation is finite, with every radius bounded below by $\ell_0e^{-3\Xi}>0$. Properness of the block embeddings and their ordered static cuts gives one global cavity; infinite static tails make its center complete. There are no new singular sources at the cuts, and local DEC survives positive rescaling and smooth joining. The exterior frame \eqref{eq:Phi} is not restarted. We obtain exactly
\begin{equation}
\frac{m_f}{m_i}=\frac{\ell_f}{\ell_0}=e^{-3\Xi},\quad
\frac{Q_f}{Q_i}=e^{2\Xi},\quad v_f=\tanh\Xi.
\end{equation}

\section{Measuring displacement after braking}
\label{sec:mission}
\subsection{Acceleration, cruise and braking}
After the positive leg, hold $a=0$ and $\chi=\Xi$ for a finite retarded duration $C\geq0$. Then apply the same pulse magnitudes at the new initial scale $\ell_0e^{-3\Xi}$, reflected by $q\mapsto-q$, $a\mapsto-a$. This is an isometry of the exterior and a spatial reflection of the wall embedding; in particular $\beta\mapsto-\beta$. The mass law remains $m'=-3m|a|$. Braking therefore has
\begin{equation}
T^+_{uu}=\frac{3m|a|(1+q)}{4\pi r^2}\geq0,
\end{equation}
and inherits surface DEC. The same spherical contractions follow the braking pulses. Interior axes can be aligned by the reflection without boosting the center.

The rapidity satisfies $0\leq\chi\leq\Xi$ with $\chi=0$ at both ends of the motion. The final mass and radius satisfy
\begin{equation}
\frac{m_f}{m_i}=\frac{\ell_f}{\ell_0}=e^{-6\Xi}>0.
\label{eq:missionmass}
\end{equation}
The initial and final cavities are Euclidean balls in the interior Minkowski geometry. Their proper volumes therefore satisfy
\begin{equation}
\frac{V_f}{V_i}=\left(\frac{\ell_f}{\ell_0}\right)^3=e^{-18\Xi}.
\label{eq:missionvolume}
\end{equation}
This endpoint relation uses the prescribed spherical contractions.
The finite-radius final cavity still contains the same complete geodesic. The equality of endpoint frequency ratios now identifies rest-to-rest motion; it alone cannot establish a displacement.

\begin{figure}[htbp]
\centering\includegraphics[width=0.62\linewidth]{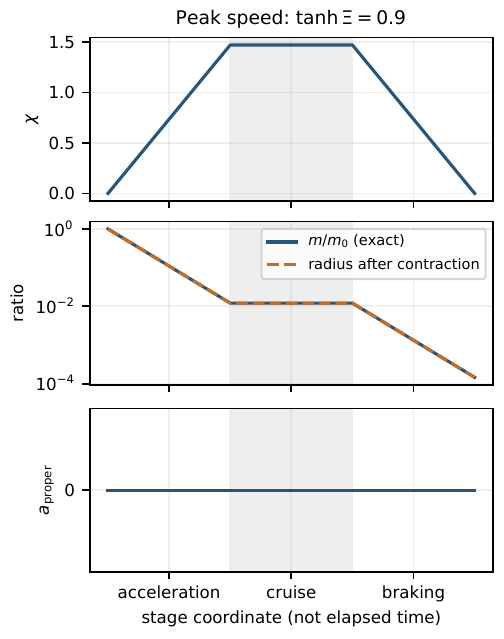}
\caption{Motion with $\tanh\Xi=0.9$. The horizontal coordinate tracks the stages of the trip and is linear in the absolute rapidity accumulated during each burn. The mass ratio $m/m_0=e^{-3\Xi_{\rm acc}}$ at accumulated absolute rapidity $\Xi_{\rm acc}$ equals the radius ratio at the ends of the spherical contractions. Both ratios reach $19^{-3}\simeq1.458\times10^{-4}$ after braking. The passenger has zero proper acceleration throughout.}
\label{fig:relations}
\end{figure}

Figure~\ref{fig:mission} distinguishes the exterior phases from the single interior inertial line. Figure~\ref{fig:relations} displays their exact rapidity and mass relations. The spherical contractions preserve that geodesic while reducing the cavity radius. The radius curve interpolates between the values at the ends of the contractions.

\subsection{Two proper clocks measure the displacement}
Place test observers at $x=y=0$, $z=\pm L$ in the single chart \eqref{eq:Phi}. They are sustained at these positions and use the actual exterior metric for their proper times. Choose one central emission in the initial static interval and one in the final static interval, allowing both photon pairs to cross the wall within those intervals. Each pair reaches the two wall poles at the same retarded time, denoted $u_i$ and $u_f$. Define
\begin{equation}
D_{\rm op}:=\lim_{L\to\infty}
\frac{\Delta\tau_-(L)-\Delta\tau_+(L)}2,
\label{eq:Dop}
\end{equation}
where each $\Delta\tau$ is its own interval between receptions. Individual clock offsets cancel; their synchronization is unnecessary.

For $s=\pm1$ and $L>\sup_{[u_i,u_f]}|Z^z|$, the real outward null ray from a cut $u$ reaches the observer at
\begin{align}
t_s(u)&=Z^0(u)+L-sZ^z(u),\nonumber\\
r_s(u)&=(L-sZ^z(u))e^{-s\chi(u)},\nonumber\\
\frac{dt_s}{du}&=e^{-s\chi(u)}>0.
\label{eq:arrival}
\end{align}
These are geodesics of $g_+$, since $g_{rr}=0$ and $\Gamma^\mu_{rr}=0$. They match the outgoing radial interior photons at the static spherical cuts. Although their images under $\Phi$ are straight, the observer clocks are not Minkowski clocks. Direct evaluation gives
\begin{equation}
\frac{d\tau_s}{du}=
\sqrt{e^{-2s\chi}-\frac{2m e^{s\chi}}{L-sZ^z}}.
\label{eq:clock}
\end{equation}
Let $Z_{\max}=\sup_{[u_i,u_f]}|Z^z|$ and $m_{\max}=\sup m$. For $L>Z_{\max}+2m_{\max}e^{3\Xi}$, the observers are timelike throughout the receptions and
\begin{equation}
0\leq e^{-s\chi}-\frac{d\tau_s}{du}
\leq\frac{2m_{\max}e^{2\Xi}}{L-Z_{\max}}.
\label{eq:clockbound}
\end{equation}
Indeed $\sqrt A-\sqrt{A-e}=e/(\sqrt A+\sqrt{A-e})\leq e/\sqrt A$. The finite interval $[u_i,u_f]$ is independent of $L$, so the integrated error tends to zero. Equations~\eqref{eq:Dop}--\eqref{eq:clockbound} prove
\begin{align}
D_{\rm op}&=Z^z(u_f)-Z^z(u_i)
 =\int_{u_i}^{u_f}\sinh\chi(u)\,du\nonumber\\
&=D_{\rm burn}+C\sinh\Xi>0.
\label{eq:transport}
\end{align}
Here $D_{\rm burn}$ includes both pulse and contraction legs. It is positive even at $C=0$: the last contraction of the accelerating leg has positive duration at $\chi=\Xi$. The measurement identifies the positions of the same central emitter in its static ends. It does not identify that emitter with $Z$ during the burns. The observer family specifies the exterior frame; the distance is not asserted to be invariant under a boost of that frame.

At fixed $\ell_0,\Xi$, any target $D\geq D_{\rm burn}$ is obtained by $C=(D-D_{\rm burn})/\sinh\Xi$. This is not a claim that every smaller distance is achievable at the same initial radius. Moreover the auxiliary endpoint separation obeys $D_{\rm op}/\Delta Z^0\leq\tanh\Xi<1$. The construction is subluminal. It asserts no exception to Olum's WEC obstruction to superluminal travel under his path and genericity assumptions \cite{Olum1998}, or to the weak-field NEC time-delay result of Visser, Bassett and Liberati \cite{VisserBassettLiberati1999}.

Writing $U=u_f-u_i$ and $\lambda=(L-Z_{\max})/(2m_{\max}e^{3\Xi})>1$, Eq.~\eqref{eq:clockbound} bounds the finite-distance error of the half-difference of proper-clock intervals by $\epsilon_D\leq Ue^{-\Xi}/\lambda$. Thus increasing the separation from the source reduces the error bound in inverse proportion to $L-Z_{\max}$. No synchronization of clock offsets enters the measurement.

\subsection{Energy budget and physical scales}
In the fixed exterior frame the radiated energy is the difference of the endpoint energies,
\begin{equation}
E_{\rm rad}=P_i^0-P_f^0=m_i\cosh\chi_i-m_f\cosh\chi_f.
\label{eq:missionenergy}
\end{equation}
A leg from rest to rapidity $\Xi$ radiates $m_i-m_f\cosh\Xi$. For the full trip the shell starts and ends at rest, so the energy carried away is $(m_i-m_f)c^2$ in physical units. The mass law follows from $m'=-3m|a|$. The radius law also uses the contractions that restore the initial compactness after each pulse.

For $\tanh\Xi=0.9$ the radius ratio for one leg is $19^{-3/2}$. The full trip leaves $19^{-3}\simeq1.458\times10^{-4}$ of the initial mass and radius (Fig.~\ref{fig:relations}). An initial cavity of radius $10\,{\rm m}$ would end with a radius of about $1.458\,{\rm mm}$. At $2m/\ell=3/4$, its initial mass would be $3\ell_0c^2/(8G)\simeq5.05\times10^{27}\,{\rm kg}$.

The sufficient amplitude also sets the duration of this particular schedule. Put $k_0=e^{-3\kappa_0}$ and $\mathcal G=(1-e^{-3\Xi})/(1-k_0)$. Summing the successive length scales gives
\begin{align}
\ell_0\mathcal G&\leq\sum_j\ell_j\leq\ell_0(\mathcal G+1),\nonumber\\
1000\sum_j\ell_j&\leq U_{\rm leg}\leq4000\ell_0(\mathcal G+1).
\label{eq:legduration}
\end{align}
The extra unit allows for a partial final pulse. Each pulse lasts $1000\ell_j$ in exterior retarded time. During the subsequent contraction $du/d\tau=(F_+-v)/(1-x)<3$ by the bounds on $x$ and $v$ in Sect.~\ref{sec:finite}. This gives the upper bound in Eq.~\eqref{eq:legduration}. For both legs multiply that upper bound by $1+e^{-3\Xi}$ and add the cruise duration $C$.

Numerical integration gives $B_0\simeq0.3838173$. At $\alpha_*$ a full pulse supplies $\kappa_0\simeq8.94\times10^{-131}$ in rapidity. Reaching $0.9c$ therefore takes about $1.65\times10^{130}$ pulses per leg. For the first leg, $1000\mathcal G\simeq3.685\times10^{132}$. Rounding the pulse contribution down and the upper estimate up gives
$3.6\times10^{132}\ell_0\leq U_{\rm leg}\leq1.5\times10^{133}\ell_0$.
The small amplitude is sufficient for the existence proof. The calculation places no lower bound on the duration of other admissible schedules.

\section{Conclusions}
The shell returns to rest in the exterior frame while the same inertial line remains inside the cavity. The equatorial slope fixes the motion of the center, and the contractions keep each new pulse within the range where the junction stress satisfies both energy conditions. The exterior clock intervals distinguish this transport from a round trip to the starting point.

The wall also changes shape. The first variation translates a sphere, whereas the second has a nonspherical part. On a central interval of interior time the remainder estimate in Appendix~\ref{app:remainder} carries that distinction to the exact wall for $0<\alpha\leq\alpha_{\rm rem}$.

The cost of the construction is particularly clear at high rapidity. Restoring compactness after each pulse shrinks the cavity in the same proportion as the mass. A natural question is whether several layers could separate the scale of an inner cavity from that of the radiating boundary. Such a model would have to retain the geodesic across all the junctions. A complementary problem is to derive the required boundary motion from an elastic law coupled to photon emission, extending the local material problem studied by Le \cite{Le2026} to a complete trip.

\backmatter

\bmhead{Acknowledgements}
We acknowledge the support of Astrum Drive Technologies and the Universidad Central de Venezuela.

\section*{Statements and Declarations}
\paragraph{Author contributions.}
Nelson Bol\'{\i}var developed the model, carried out the calculations and wrote the manuscript. Gabriel Abell\'an verified the calculations and reviewed the manuscript. Ivaylo Vasilev contributed to the conceptualization of the study and reviewed the manuscript.
\paragraph{Funding.} This work received no specific grant funding.

\paragraph{Competing interests.} The authors disclose their affiliations with Astrum Drive Technologies and declare no other competing interests.

\paragraph{AI disclosure.} The authors used AI-based tools to assist with manuscript drafting and editing, analytical development, and the development and checking of computational code. The authors critically reviewed the AI-assisted outputs, checked the derivations and calculations, and take full responsibility for the content of the manuscript.
\paragraph{Data availability.} The manuscript gives the pulse profile, parameter ranges and bounds used in the analysis. Online Resource 1 contains interval calculations for the surface stresses and the data and scripts for Figs.~2--6.

\begin{appendices}
\counterwithin{equation}{section}
\renewcommand{\theequation}{\thesection\arabic{equation}}
\section{Analytic construction of the wall}
\label{app:existence}
For $m_c\in[369/1000,3/8]$, recenter $m=m_c+d_0$, $a=d_1$, $m'=d_2$, $a'=d_3$. Exact coefficient bounds for \eqref{eq:H} show that $H$ is holomorphic on $|q|<4$ and the radius-$10^{-5}$ polydisc of its nine arguments $(J,d)$. The denominator has no zero there, $|H|<8\times10^{-9}$, and the value and first argument derivatives vanish at $J=d=0$. In particular $P_{R_{qq}}(q,0)=4m_c(2m_c-1)\ne0$. These are coefficient bounds on a complex domain, not estimates at sample points.

For $u_c\in(0,L_0)$, let $d_* =\min(u_c,L_0-u_c)$, $\rho_* =\min(1,d_*/8)$ and $m_c=m(u_c)$. With supremum norms on $|u-u_c|<\rho_*$, define
\begin{align}
\epsilon&=\|m-m_c\|+\|a\|+\|\beta\|,\nonumber\\
\mathfrak M&=10^{30},\quad \eta_0=(128\mathfrak M)^{-1},\nonumber\\
c_0&=(512\mathfrak M)^{-2},\quad b_0=c_0\eta_0^2.
\end{align}
The data denominator remains separated from zero, and
\begin{equation}
0<\epsilon\leq1000\alpha\rho_*^{-1}e^{-250/d_*}
\leq b_0\rho_*^{12}.
\label{eq:databound}
\end{equation}
The last inequality follows from $\alpha\leq b_0/1000=\alpha_*$ and exponential domination of $\rho_*^{-13}$. This bounds the sum of the three data norms.

Set $J=(Y,U,V,A,B)$. The exact first-order system is
\begin{align}
Y_q&=V,\quad U_q=B,\quad V_q=H,\quad A_q=B_u,\nonumber\\
B_q&=H_YU+H_UA+H_VB+H_AA_u\nonumber\\
&\quad+H_BB_u+H_d\cdot d_u.
\label{eq:jetsystem}
\end{align}
Its datum is $(0,0,\beta,0,\beta')$. Subtract
$J_{\rm aff}=(q\beta,q\beta',\beta,q\beta'',\beta')$ and put
\begin{align}
J&=J_{\rm aff}+\delta S W,\quad \delta=\sqrt\epsilon/\rho_*^2,\nonumber\\
S&=\operatorname{diag}(1,1,\eta,1,\eta),\quad \eta=\eta_0\rho_*^2.
\end{align}
For each disk these are constant parameters when differentiating in $u$. On the Banach spaces of bounded holomorphic vectors on $|u-u_c|<\rho_*(1+s)/4$, the transformed right-hand side $\mathcal F$ obeys the following local estimates for $\|W\|_s,\|V\|_s\leq1$:
\begin{align}
\|\mathcal F(W)-\mathcal F(V)\|_{s'}
&\leq\frac{\|W-V\|_s}{32(s-s')},\nonumber\\
\|\mathcal F(0)\|_s&\leq\frac1{256(1-s)},\qquad 0\leq s'<s<1.
\end{align}
The estimates follow from Cauchy on the outer polydisc, the zero first jet of $H$, and \eqref{eq:databound}. The transformed field is jointly holomorphic and commutes with restriction between disks. These properties are needed in addition to the two inequalities.

A positive majorant for the coefficient recursion of $W$ is
\begin{equation}
h=\frac{z/256}{1-z/4}
 +\frac{ez/32}{1-z/4}\frac{eh}{1-eh}.
\end{equation}
At $z=3/2$, $h=1/40$ is a strict supersolution. Polarization costs at most $e^k$ for degree $k$, while successive temporal-radius losses are bounded by $(n/(n-1))^{n-1}\leq e$. The first coefficient is estimated directly. Positive iteration of the majorant therefore bounds every coefficient, giving convergence, not merely a finite truncation. Taking $s=1/4$ yields a holomorphic solution on $|u-u_c|<5\rho_*/16$, $|q|<9/8$, with $\|W\|\leq1/40$.

The coefficient recursion determines a unique solution. Solutions for overlapping disks therefore agree; reality follows by conjugation and uniqueness. To ensure integrability of the computed jets, set $C_1=Y_u-U$, $C_2=U_u-A$, $C_3=V_u-B$. Equation~\eqref{eq:jetsystem} gives
\begin{align}
(C_1)_q&=C_3,\quad (C_2)_q=0,\nonumber\\
(C_3)_q&=H_YC_1+H_UC_2+H_VC_3.
\end{align}
The zero data imply $C_1=C_2=C_3=0$. Hence the fields are derivatives of the same $R$.

Cauchy and \eqref{eq:databound} give
\begin{equation}
|J|\leq32\epsilon/\rho_*^2+\sqrt\epsilon/(2\rho_*^2)
\leq32b_0+\sqrt{b_0}/2<10^{-6}.
\end{equation}
Also $|R_{qq}|<8\times10^{-9}$. All fixed-order derivatives near each endpoint are bounded by a power of $\rho_*^{-1}$ times $e^{-125/d_*}$. They tend to zero, so extension by $R=1$ is $C^\infty$. The angular margin permits uniform Cauchy circles on $|q|\leq17/16$.

\section{Uniform bounds on the surface stress}
\label{app:dec}
We estimate the surface stress over the following ranges of the radius, its derivatives and the exterior data:
\begin{align}
q&\in[-1,1],\quad R\in[1-10^{-4},1+10^{-4}],\nonumber\\
|R_q|&\leq10^{-4},\quad
|R_u|,|R_{uu}|,|R_{uq}|,|R_{qq}|\leq10^{-6},\nonumber\\
m&\in[.369,.375],\quad a\in[0,10^{-5}],\nonumber\\
m'&\in[-1.2\times10^{-5},0],\quad |a'|\leq10^{-6}.
\end{align}
Exterior curvature is differentiated before inserting the wall data. For the interior embedding, second derivatives of $(T,z)$ are recovered from the connection of the flat metric $b$; derivatives of $R\sqrt w$ supply the remaining components. Orthogonality and normalization determine the outward normal. Thus both second forms belong to the embeddings used in Sec.~\ref{sec:exact}. Angular factors are canceled before interval evaluation, with the poles evaluated in regular sphere charts.

After suppressing a common positive factor, write the orthonormal surface stress as energy density $\sigma$, flux $f_s$, and pressures $p_1,p_2$. The following conditions suffice for a type-I surface stress tensor satisfying the DEC.
\begin{align}
\mathcal D&=(\sigma+p_1)^2-4f_s^2>0,\quad \sigma+p_1>0,\nonumber\\
e_s&=\tfrac12(\sigma-p_1+\sqrt{\mathcal D}),\nonumber\\
P_1&=\tfrac12(-\sigma+p_1+\sqrt{\mathcal D}),\nonumber\\
\sigma-p_1&>0,\qquad e_s\pm p_2>0.
\end{align}
These inequalities imply $e_s>|P_1|,|p_2|$ and $e_s>0$. We bounded the expressions in two independent ways. The first calculation used intervals with 160-bit precision on 200 angular cells and the full ranges of the other variables. The second used dyadic rational intervals covering the same domain. At the poles the flux vanishes and the pressures agree exactly. The domain includes every point of the constructed wall, even though its parameters vary independently in the estimate.

For SEC the same reconstruction uses the physical normalization, with no suppressed factor. In the Type-I frame the four decisive quantities have the following conservative rational interval bounds on the stated closed parameter domain.
\begin{align}
8\pi R_0\epsilon&\geq0.829241,\nonumber\\
8\pi R_0(\epsilon+P_1)&\geq1.093707,\nonumber\\
8\pi R_0(\epsilon+P_2)&\geq0.943387,\nonumber\\
8\pi R_0(\epsilon+P_1+P_2)&\geq1.207837.
\label{eq:SECbounds}
\end{align}
We rounded each lower bound down after interval evaluation with outward rounding. The angular cells cover $[-1,1]$, and the other variables retain their full ranges. Cancelling coordinate factors before evaluation gives continuous expressions at both poles with denominators bounded away from zero.

The link to the constructed wall follows quantitatively from $|J|<10^{-6}$, $|R_{qq}|<8\times10^{-9}$, $|a'|\leq b_0$, and $|m'|\leq9\alpha/8$. These place the values and derivatives on the wall in the ranges used above. The embedding \eqref{eq:embedding} is smooth in sphere charts because its scalar coefficients are smooth functions of $q=n_3$ on an extended angular strip. No coordinate pole is a boundary carrying an additional source.

At each temporal join, the pulse and the contraction meet on the same static sphere with equal mass, radius and interior embedding. Exponential endpoint decay makes all nonconstant derivatives vanish. The positive clock changes $dT/d\tau=F_-$ and $du/d\tau=(F_+-v)/(1-x)$ preserve this endpoint flatness; at $v=0$ they give $dT/du=\sqrt{1-x}$, equal to the static pulse clock. Hence the coordinate identifications match the first derivatives of the metric as well as the induced wall metric. There is no cut-supported curvature measure. The continuous metric has only the normal Israel jump on the physical wall and no derivative of a delta.

Reflection of a pulse is an isometry, and positive rescaling multiplies orthonormal surface stresses by a positive inverse length. Thus both preserve SEC. The contractions and the interval of uniform motion satisfy Eq.~\eqref{eq:SECthreshold}; the bulk obeys SEC by Eq.~\eqref{eq:source}. Equation~\eqref{eq:SECcone} makes each surface trace-reversed contraction nonnegative. Their finite sum with the nonnegative bulk measure proves distributional SEC for the entire motion. Surface inequalities are strict; vacuum and null radiation may saturate them. This argument uses the constructed smooth joins and does not assume that DEC alone implies SEC.

\section{Supported cabins and the earlier linear restriction}
\label{app:supported}
Flatness makes a freely falling observer inertial; it does not make a supported observer geodesic. For a rigid stationary cabin treated to first order in a photon-rocket acceleration, the zero-dipole junction gives $a_{\rm in}=a/N^2$, with $N^2=1-2M/R$. A wall-supported passenger reads this acceleration. Mass-dipole bounds in that restricted model constrain the support field, not every admissible deformable junction. The nonzero derivative \eqref{eq:beta}, the changing wall shape and the spherical contractions remove the fixed-cabin assumptions. Consequently the supported-cabin result does not imply that keeping a geodesic test passenger inside a radiatively transported cavity requires negative mass.

\section{Formal second-order wall geometry}
\label{app:shape}
Write $R=1+\alpha b_1q+\alpha^2 r_2+\cdots$, and let $I'=f_0$, $I(0)=0$. Expanding the prescribed boundary slope gives
\begin{equation}
b_2=44f_0^2-8f_0I+32f_0f_0'-8If_0'.
\end{equation}
The first coefficient of $P$ is $-3r_{1,qq}/8$. At second order the flatness equation gives $r_2=b_2q+Q_2q^2$, where
\begin{align}
Q_2={}&\frac{116}{9}f_0^2+\frac{320}{9}f_0f_0'
+\frac{64}{9}f_0f_0''+\frac{688}{9}(f_0')^2\nonumber\\
&+\frac{256}{3}f_0'f_0''+\frac{256}{9}(f_0'')^2.
\end{align}
The second coefficient of Eq.~\eqref{eq:flatness} is $[\alpha^2]P=-3(r_{2,qq}-2Q_2)/8$. Thus the displayed $r_2$ satisfies flatness and both data $r_2(u,0)=0$, $r_{2,q}(u,0)=b_2$ identically.

For the interior embedding write $T=u/2+\alpha t_1+\alpha^2t_2+\cdots$ and $z=q+\alpha z_1+\alpha^2z_2+\cdots$. The metric pullback $b=-dT^2+dz^2$ gives
\begin{align}
t_1&=j_1+\lambda_1 q,\quad j_1'=\frac94 I,\quad j_1(0)=0,\nonumber\\
\lambda_1&=-\frac{22f_0+16f_0'}3,\quad z_1=b_1q^2,\nonumber\\
z_2&=Q_2q^3+b_2q^2+k_2q,\nonumber\\
k_2&=\frac{70}{3}f_0^2+32f_0f_0'+\frac{32}{3}(f_0')^2.
\end{align}
Writing $E_2,F_2,G_2$ for the second coefficients of Eq.~\eqref{eq:quotient}, the pullback equations are
\begin{align}
E_2&=-t_{2,u}-t_{1,u}^2+z_{1,u}^2,\nonumber\\
F_2&=-\tfrac12t_{2,q}-t_{1,u}t_{1,q}+z_{2,u}+z_{1,u}z_{1,q},\nonumber\\
G_2&=-t_{1,q}^2+2z_{2,q}+z_{1,q}^2.
\end{align}
They determine $z_2$ with $z_2(u,0)=0$ and fix $t_2$ with the equatorial clock. The explicit primitive of $t_2$ is unnecessary for the shape coefficient. Equal-$T$ inversion gives $u=2T-2\alpha t_1(2T,q)+\cdots$; the second-order inverse term multiplies time-independent zeroth-order section coordinates and therefore drops out. The second-order coefficient of $\rho^2+(z-\alpha b_1)^2$ is
\begin{equation}
b_1^2+(2b_2-4j_1b_1')q+
(2Q_2+2k_2-b_1^2-4\lambda_1 b_1')q^2.
\end{equation}
Subtracting the pole midpoint and pole-radius terms removes the constant and dipole. The remaining coefficient is $(q^2-1)(2Q_2+2k_2-b_1^2-4\lambda_1 b_1')$, which reduces exactly to Eq.~\eqref{eq:shapeCoefficient}. Polynomial dependence on $q$ gives regular limits at both poles. The coefficients vanish to all orders at the pulse endpoints. The coefficient calculation is formal. Appendix~\ref{app:remainder} identifies these coefficients with those of the exact wall on an interior slab and bounds its complete Taylor remainder.

\section{A finite-amplitude nonspherical section}
\label{app:remainder}
The formal coefficients of Appendix~\ref{app:shape} describe the exact wall on a parameter domain where its dependence on $\alpha$ is holomorphic. We establish that dependence on an interior time slab, construct the equal-time observable on the same domain, and bound its complete Taylor tail. The resulting amplitude bound is sufficient, not optimal.

\subsection{Uniform parameter dependence}
Let
\begin{align}
\Omega&=\bigcup_{u_c\in[450,550]}
 \{u\in\mathbb C:|u-u_c|<1/4\},\nonumber\\
r_\alpha&=10^{-140},\qquad
\epsilon_b=10^{-134},\qquad b=10^{-130}.
\end{align}
Continue the positive-pulse formula $m=(3/8)e^{-3\alpha I}$ analytically in $\alpha$, with $I'=f_0$ and $I(0)=0$. This continuation uses $m'=-3ma$; it does not continue $|\alpha|$. On each outer disk $|u-u_c|<1$, coefficient and data bounds give
\begin{equation}
\|m-3/8\|+\|a\|+\|\beta\|\leq\epsilon_b
\qquad (|\alpha|<r_\alpha).
\end{equation}
Cauchy on the half disk bounds the derivatives of $\beta$ through order three. Consequently each component of $J_{\rm aff}$, its $u$ derivative, $d=(m-3/8,a,m',a')$ and $d_u$ is bounded by $b$ for $|q|<4$.

Use the fixed rescaling
\begin{align}
J&=J_{\rm aff}+\delta S W,\qquad
\delta=10^{-67},\quad \eta=(128\times10^{30})^{-1},\nonumber\\
S&=\operatorname{diag}(1,1,\eta,1,\eta).
\end{align}
Unlike a rescaling by a data norm depending on $\alpha$, these constants remain fixed at $\alpha=0$. The bounds on the complex coefficients of $H$ in Appendix~\ref{app:existence} apply with center $m_c=3/8$. On the half polydisc, every coordinate derivative through order three is bounded by
\begin{equation}
k!\,\frac{8\times10^{-9}}{(5\times10^{-6})^k}
<D_H,\qquad D_H=10^{12},\quad 0\leq k\leq3.
\end{equation}
The vanishing value and first jet of $H$ make its translated source quadratic in the data. On the same local unit ball $\|W\|_s,\|V\|_s\leq1$ used in Appendix~\ref{app:existence}, the exact transformed jet field therefore has the sufficient source and Lipschitz constants
\begin{align}
K_f&=\frac{162D_Hb^2}{\delta\eta}<\frac1{256},\nonumber\\
C_f&=5\eta+\frac{2000D_H(\delta+b)}{\eta}<\frac1{32}.
\end{align}
For clarity, the linear terms in the jet system are $L_{13}=L_{25}=N_{45}=1$; all other entries vanish. Its quasilinear part has $Q_{54}=H_{J_4}$ and $Q_{55}=H_{J_5}$. Thus $S^{-1}LS=\eta L$ and $S^{-1}NS=\eta N$. Cauchy supplies one factor $4/(s-s')$ for the only temporal derivative. Taylor bounds for the remaining products give the displayed constants.

Apply the coefficient recursion of Appendix~\ref{app:existence} in spaces whose norm also takes the supremum over $|\alpha|<r_\alpha$. The same positive majorant converges with $\|W\|\leq1/40$ on $|u-u_c|<5/16$, $|q|<9/8$. Its convergence is uniform in $\alpha$; hence the limit is jointly holomorphic. Coefficient uniqueness glues overlapping disks, the homogeneous jet constraints give integrability, and conjugation gives the real branch. In particular, on $\Omega$, $|q|<17/16$, $|\alpha|<r_\alpha$,
\begin{equation}
\max(|R-1|,|R_u|,|R_q|,|R_{uu}|,|R_{uq}|)
\leq b+\delta/40<10^{-60}.
\label{eq:parameterjets}
\end{equation}

\subsection{The interior clock and the shape observable}
Choose the branches
\begin{equation}
e=\sqrt{-E},\qquad j=\sqrt{-\Delta},\qquad
f_c=-F/e,\qquad h_c=j/e,
\end{equation}
equal to $e=j=1/2$, $f_c=0$, $h_c=1$ at $\alpha=0$. The orthonormal forms are
$\theta^0=e\,du+f_c\,dq$, $\theta^1=h_c\,dq$. Their connection obeys
\begin{align}
\omega_u&=(e_q-f_{c,u})/h_c,\nonumber\\
\omega_q&=(h_{c,u}+f_c\omega_u)/e,\nonumber\\
\partial_u\omega_q-\partial_q\omega_u
&=\frac{P}{4(eh_c)^3}=0.
\end{align}
The datum \eqref{eq:beta} gives $\omega_u(u,0)=0$. Therefore
$\psi(u,q)=\int_0^q\omega_q(u,x)\,dx$ satisfies $d\psi=\omega$, and
\begin{align}
d\widehat T&=\cosh\psi\,\theta^0+\sinh\psi\,\theta^1,\nonumber\\
dz&=\sinh\psi\,\theta^0+\cosh\psi\,\theta^1
\end{align}
are closed. Set $\widehat T(500,0;\alpha)=0$ and $z(u,0;\alpha)=0$. This merely changes the additive origin of the interior clock.

Exact coefficient bounds using \eqref{eq:parameterjets} separate both square-root arguments from zero. On $\Omega$, $|q|<33/32$ and the full parameter disk, they give the conservative bounds
\begin{align}
|\widehat T_u-1/2|&<10^{-50},\nonumber\\
|\widehat T-(u-500)/2|&<10^{-48},\nonumber\\
|z-q|&<2\times10^{-50}.
\end{align}
Define the clock domain
\begin{equation}
\mathcal I=\bigcup_{\tau_c\in[-20,20]}
 \{\tau\in\mathbb C:|\tau-\tau_c|<1/64\}.
\end{equation}
For $u_0=500+2\tau$, the disk $|u-u_0|\leq1/16$ lies in $\Omega$. Writing $\widehat T=(u-500)/2+e_T$, the equation $\widehat T=\tau$ becomes $u=u_0-2e_T(u,q;\alpha)$. This map has derivative modulus below $2\times10^{-50}$ and maps the disk into itself. Its unique fixed point $\widehat U$ is jointly holomorphic, with $|\widehat U-u_0|<2\times10^{-48}$.

Evaluate the pole-centered residual \eqref{eq:shapeResidual} on this branch and denote it by $\widehat{\mathcal Q}(\tau,q;\alpha)$. Since $\rho^2=R^2(1-q^2)$, its definition introduces no square-root singularity at the poles. The height bound controls both pole positions; the resulting sufficient bound is
\begin{equation}
|\widehat{\mathcal Q}|<M_s,\qquad M_s=10^{-45},
\label{eq:shapeholomorphicbound}
\end{equation}
uniformly on $\mathcal I$, $|q|<33/32$, $|\alpha|<r_\alpha$.

\subsection{Coefficient transfer and the complete remainder}
Holomorphy permits differentiation of the exact curvature equation and the exact Cauchy data in $\alpha$. The linearization at the background is $-(3/8)\partial_q^2$. Each coefficient problem is consequently a uniquely determined second-order Cauchy equation in $q$. Thus the formal wall coefficients in Appendix~\ref{app:shape} are Taylor coefficients of the exact branch. The normalized coframe and the holomorphic inverse transfer the embedding and section coefficients as well.

The clock shift from $T$ to $\widehat T$ depends on $\alpha$, but cannot alter the second coefficient of the residual because its zeroth and first coefficients vanish. The time-independent background section also removes the second inverse-clock coefficient. Hence
\begin{align}
[\alpha^0]\widehat{\mathcal Q}
&=[\alpha^1]\widehat{\mathcal Q}=0,\nonumber\\
[\alpha^2]\widehat{\mathcal Q}
&=C(500+2\tau)(q^2-1).
\end{align}
Cauchy's coefficient inequality applied to \eqref{eq:shapeholomorphicbound}, followed by the entire geometric tail from order three, gives
\begin{align}
&\left|\widehat{\mathcal Q}
-\alpha^2 C(500+2\tau)(q^2-1)\right|\nonumber\\
&\hspace{1cm}\leq
M_s\frac{(|\alpha|/r_\alpha)^3}{1-|\alpha|/r_\alpha},
\qquad |\alpha|<r_\alpha.
\label{eq:shaperemainder}
\end{align}
This bounds all remaining orders, rather than a finite truncation.

At the central section $\tau=0$, $q=0$, the second coefficient is
$-c_*$, where $c_*=143559187628/2197265625$. Take the upper bound on the amplitude to be
$\alpha_{\rm rem}=10^{-376}$. For real $0<\alpha\leq\alpha_{\rm rem}$,
the right-hand side of \eqref{eq:shaperemainder} divided by $\alpha^2$ is at most
\begin{equation}
\frac{1/10}{1-10^{-236}}<\frac{101}{1000}
< c_*-65.
\end{equation}
Therefore
\begin{equation}
\widehat{\mathcal Q}(0,0;\alpha)<-65\alpha^2<0.
\label{eq:finiteamplitudeshape}
\end{equation}
A round axisymmetric section has zero residual relative to its pole sphere, so \eqref{eq:finiteamplitudeshape} proves a nonspherical exact section at nonzero amplitude. The relative remainder is below $0.16\%$ of $c_*\alpha^2$ on this interval. The result concerns an interior pulse slab; it does not supply parameter-uniform remainder bounds at the pulse endpoints or certify the amplified profiles of Fig.~\ref{fig:temporalshape} as finite-amplitude sections.

\end{appendices}

\end{document}